\pdfoutput=1
\documentclass[conference,a4paper]{IEEEtran}
\IEEEoverridecommandlockouts

\usepackage[T1]{fontenc}
\usepackage{cite}
\usepackage{amsmath,amssymb,amsfonts}
\usepackage{graphicx}
\usepackage{textcomp}
\usepackage{xcolor}
\usepackage{booktabs,multirow,array}
\usepackage{siunitx}
\PassOptionsToPackage{hyphens}{url}
\usepackage[hidelinks]{hyperref}
\usepackage{orcidlink}

\newcommand{\degC}{\,\textdegree{}C}
\newcommand{\doi}[1]{doi:~\href{https://doi.org/#1}{\mbox{\nolinkurl{#1}}}}

\hypersetup{
  pdftitle={Analysis and Characterization of the Energy Consumption in an Electric Bus Fleet (author version)},
  pdfauthor={Sammy Jablonski, Benedikt Tepe, Yuqing Zhao, Andreas Jossen},
  pdfsubject={Author version of NEIS 2023, pp. 255-261, IEEE Xplore 10556667},
  pdfkeywords={electric buses, energy consumption, ambient temperature, heating strategy, fleet data}}

\begin{document}
\bstctlcite{IEEEexample:BSTcontrol}

\title{Analysis and Characterization of the Energy Consumption in an Electric Bus Fleet%
\thanks{Revised author version of a paper first published in \emph{Proc.\ NEIS 2023}, VDE VERLAG, pp.~255--261, \url{https://ieeexplore.ieee.org/document/10556667}; \textcopyright{}~VDE VERLAG GMBH, reused with permission. Changes: IEEE layout; figures redrawn from the original data; abstract and Table~\ref{tab:fleet} caption shortened; keywords revised; language and references corrected; and a few statements corrected or updated. Data and numerical results are unchanged. Please cite this version together with the original.}}

\author{\IEEEauthorblockN{Sammy Jablonski\IEEEauthorrefmark{1}\,\orcidlink{0009-0001-0865-8558}, Benedikt Tepe\,\orcidlink{0000-0001-9697-0447}, Yuqing Zhao, Andreas Jossen\,\orcidlink{0000-0003-0964-1405}}
\IEEEauthorblockA{Chair of Electrical Energy Storage Technology, Department of Energy and Process Engineering,\\
School of Engineering and Design, Technical University of Munich (TUM), Munich, Germany\\
\IEEEauthorrefmark{1}sammy.jablonski@tum.de}}

\maketitle

\begin{abstract}
This study analyzes the energy consumption of 101 battery electric buses (EBs) operated by Hamburger Hochbahn AG with respect to bus type, ambient temperature, season, and weather; the analysis and profile data are published as open data. Consumption is lowest at 20 to 22\degC. Under these reference conditions, non-articulated EBs consume about 0.92~kWh/km on average and articulated EBs about 1.27~kWh/km, which suggests a linear relation with the empty weight. Above this range, consumption rises almost linearly, primarily due to air conditioning, by about 20\% for non-articulated and about 35\% for articulated EBs at 30\degC, which indicates a strong link to vehicle length and thus volume and surface area. Below 20\degC, consumption also rises linearly due to heating; here, we do not observe a link to vehicle length. In EBs with a hybrid heating system, fossil-fuel heating supports the electric heating below a threshold temperature, which limits the increase to 6 to 29\% above reference consumption at 0\degC, whereas EBs with electric-only heating consume 70 to 94\% more. Rainfall generally increases consumption slightly, in some cases by up to 10\%, while the effect of snowfall is inconclusive and typically below 5\%.
\end{abstract}


\section{Introduction}

\begin{table*}[t]
\caption{Fleet overview and energy consumption (EC) of the 101 EBs of Hamburger Hochbahn AG}
\label{tab:fleet}
\centering
\renewcommand{\arraystretch}{1.15}
\begin{tabular*}{\textwidth}{@{\extracolsep{\fill}}l c c c c S[table-format=3.0] S[table-format=2.0] S[table-format=1.2] S[table-format=2.0] S[table-format=2.0] S[table-format=2.0]@{}}
\toprule
 & \multicolumn{2}{c}{Battery} & \multicolumn{4}{c}{Bus} & {Median EC} & \multicolumn{3}{c}{EC increase (\%)} \\
\cmidrule(lr){2-3}\cmidrule(lr){4-7}\cmidrule(lr){8-8}\cmidrule(l){9-11}
Manufacturer & {Capacity (kWh)} & Type & Type & Heating & {Passengers} & {Count} & {(kWh/km)} & {0\degC} & {9\degC} & {30\degC} \\
\midrule
Evobus eCitaro
 & 243 & NMC & NA & HHS & 88 & 20 & 0.90 & 12 & 26 & 24 \\
\cmidrule(l){2-11}
 & \multirow{3}{*}{396} & \multirow{3}{*}{NMC} & NA & HHS & 88 & 11 & 0.87 & 29 & 29 & 19 \\
 & & & NA & EHS & 88 & 1 & 0.84 & 94 & 33 & {--} \\
 & & & AR & HHS & 146 & 10 & 1.23 & 21 & 27 & 36 \\
\cmidrule(l){2-11}
 & \multirow{3}{*}{441} & \multirow{3}{*}{LMP} & NA & HHS & 88 & 36 & 0.98 & 24 & 29 & 16 \\
 & & & NA & EHS & 88 & 2 & 1.02 & 70 & 33 & {--} \\
 & & & AR & HHS & 146 & 5 & 1.35 & 27 & 27 & 33 \\
\midrule
Solaris Urbino 12E
 & 300 & NMC & NA & HHS & 85 & 10 & 0.94 & 6 & 49 & 25 \\
\cmidrule(l){2-11}
 & \multirow{2}{*}{396} & \multirow{2}{*}{NMC} & NA & HHS & 85 & 5 & 0.82 & 14 & 64 & 21 \\
 & & & NA & EHS & 85 & 1 & 0.91 & 71 & 43 & {--} \\
\bottomrule
\end{tabular*}

\vspace{4pt}
\parbox{\textwidth}{\footnotesize Median EC at 20 to 22\degC, where all bus types consume least; increases are relative to this value. NA/AR: non-articulated (12~m)/articulated (18~m). HHS/EHS: hybrid/electric-only heating system. NMC: lithium nickel manganese cobalt. LMP: lithium metal polymer. A dash means too few trips at this temperature.}
\end{table*}

The global transportation sector is undergoing a significant transformation towards electrification. With internal combustion engines progressively making way for electrically powered vehicles, the public transportation sector is also advancing toward this electrified future \cite{iea2023,pwc2023}. This transition is exemplified by German transportation operators such as Hamburger Hochbahn AG and Berliner Verkehrsbetriebe, aiming to electrify their bus fleets by 2030 (as of 2023) \cite{randall2022,goehlich}. Regulations in Germany compel providers of public transportation services to electrify at least parts of their fleet \cite{pwc2023}. Importantly, this trend extends beyond Germany, evidenced by a substantial increase in electric bus (EB) registrations in both European and American markets \cite{iea2023}. However, China maintains a distinct lead in terms of EB shares in the public transportation sector and the number of newly registered electric buses, accounting for approximately 80\% of global EB sales \cite{iea2023}.

EBs have been shown to have higher energy efficiency compared to their diesel or compressed natural gas (CNG) counterparts \cite{misanovic2015,gis2017}. The energy consumption rate for non-articulated EBs is found between 0.95 and 1.43~kWh/km, whereas non-articulated diesel and CNG buses consume 3.90 to 4.98~kWh/km. Recently, the authors of \cite{misanovic2023} described the factors influencing consumption as a relatively new research field and showed the dependencies of several impacting factors, such as seasons, vehicle occupancy, speed, and temperature. They conducted a study on 5 identical buses with a supercapacitor of 20~kWh on a single bus line in Belgrade.

In our previous work \cite{tepe2023}, we analyzed the impact various modes of battery-powered transportation have on the battery. One key takeaway is a mean energy consumption of 1.15~kWh/km for an EB fleet of 52 buses operated by Hamburger Hochbahn AG. Regarding temperature dependency, the lowest average trip energy consumptions were found at ambient temperatures close to 21\degC. These observations align with the findings for battery electric vehicles at slow speeds in \cite{donkers2020} and electric buses in \cite{ji2022}. Away from the optimal operating temperature, consumption increases linearly at about 2.5 to 3\% per 1~K deviation in temperature due to heating and air conditioning, respectively. This rule of thumb only applies to temperatures above the threshold for fossil heating.

To the best of our knowledge, there is little research on the impact of weather on the energy consumption of EBs, especially with extensive real-world data sets, as emphasized in \cite{chen2021,liu2021}. The influence of bus types and heating strategies is also sparsely researched, especially in the context of temperature and seasonal dependence. To our knowledge, only \cite{culik2021} analyzes the energy consumption for 2 EBs with exclusively electrical heating. They also discuss the diesel consumption rate for fossil heating with ambient temperature dependence.

In light of these gaps in the literature, this study analyzes and characterizes an EB fleet with 101 battery-powered buses operated by Hamburger Hochbahn AG. The main aspects are an analysis of the influence of seasons, temperatures, and weather conditions on energy consumption. We also examine the energy behavior of different bus types found in the fleet, including non-articulated buses with a hybrid heating system (HHS), non-articulated buses with an exclusively electric heating system (EHS), and articulated buses with an HHS. Articulated buses consist of two sections connected by an articulated joint in the middle, increasing the passenger capacity, bus volume, and bus surface area significantly.

Through this research, we aim to offer valuable insights for optimizing the efficiency of EB fleets under varying climatic and weather conditions. This paper, thus, contributes to a more nuanced understanding of energy consumption patterns in EB fleets, a critical issue in the ongoing transition to sustainable public transportation.

\section{Methodology}

Hamburger Hochbahn AG supplied the data for this study, which comprises an enhanced and expanded dataset for their EB fleet. The dataset contains information on 101 buses from two manufacturers, \emph{Evobus} and \emph{Solaris}. The details of the bus models and types are enumerated in Table~\ref{tab:fleet}. The dataset is available as open data \cite{dataset}.

The fleet comprises 82 non-articulated buses equipped with a hybrid heating system (HHS), four non-articulated buses whose fossil heating system is disabled, so that they heat exclusively electrically (EHS), and 15 articulated buses with HHSs. Non-articulated EBs in the fleet have an empty weight between 13.8 and 14.6~t. The articulated EBs weigh between 20.3 and 20.7~t, about 43\% more.

Evobus supplied \emph{Mercedes-Benz eCitaro} buses with varying battery capacities and types, all equipped with heat pumps for heating. For these buses, the threshold temperature to activate the fossil heating system is 8\degC.

On the other hand, Solaris provided \emph{Solaris Urbino 12E} buses, again with differing battery capacities. Most Solaris buses lack heat pumps, except the non-articulated EHS bus shipped after 2020. The temperature threshold for activating fossil heating in Solaris' EBs is 5\degC.

The collected data includes each bus's mileage, state of charge, and ambient temperature during operation with a sampling interval of 10~s. We employed the same methodology detailed in our previous work \cite{tepe2023}. Firstly, we used \emph{SimSES}, a holistic simulation framework \cite{moeller2022}, to emulate the behavior of each bus and calculate their respective states of energy (SOE) during operation. Secondly, we identified time intervals representing a regular operation, termed \emph{trips}, subject to specific constraints. Trips longer than 2~h and shorter than 24~h with a mileage of 20 to 300~km were considered valid. Further reasoning for these constraints is explained in~\cite{tepe2023}.

This methodology yields a total of 40,279 trips across all 101 buses. For each trip, we calculate the average ambient temperature and average trip energy consumption by comparing the change in SOE with the change in mileage. Additionally, we identify the meteorological season of each trip. We use meteorological seasons, which define the three warmest and the three coldest months of the year as summer and winter.

To analyze the influence of weather on energy consumption, we used open-source weather data from the German Weather Service's Climate Data Center \cite{dwd}. We cross-referenced rain and snow data recorded at the Hamburg-Fuhlsbüttel weather station with the timeline of the trips to determine whether precipitation occurred during each trip.

With this comprehensive data collection, we conducted three primary analyses: examining the seasonal consumption patterns of EBs, investigating the influence of ambient temperature on energy consumption, and assessing the impact of precipitation, with a particular focus on rain.

\section{Seasonal Analysis}

\begin{figure}[t]
\centering
\includegraphics[width=\columnwidth]{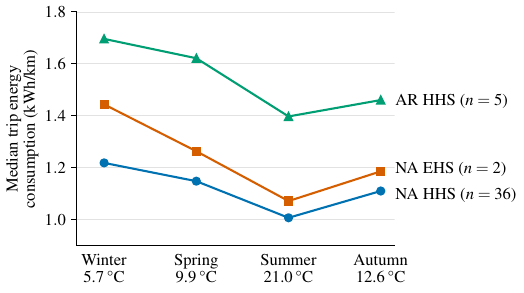}
\caption{Seasonal median energy consumptions for all bus types of the EB model: Evobus 441~kWh. AR and NA denote articulated and non-articulated buses. HHS and EHS stand for hybrid heating system and electric heating system. The average temperature of each season is given below the season name; $n$ is the number of buses.}
\label{fig:season}
\end{figure}

This section investigates the correlation between consumption behavior and meteorological seasons. Generally, the fleet exhibits the lowest energy consumption during summer, with an average ambient temperature recorded at 21.0\degC. This finding aligns with studies showing temperature-dependent energy consumption patterns \cite{misanovic2023,tepe2023}. As expected, energy consumption peaks during winter due to the low average temperature and large deviation from the optimal ambient temperature close to 21\degC.

To illustrate these findings, Fig.~\ref{fig:season} presents the seasonal energy consumption patterns for the three types of EBs within the Evobus fleet, all equipped with an installed capacity of 441~kWh. Focusing on a single EB model ensures the comparability of individual trips.

The data reveal that the deviations from median consumption across all seasons are similar during spring and autumn. However, EBs with an EHS show significantly different behavior during winter and summer. During winter, EBs with an HHS increase their consumption by 5 to 10\%, while EHS-equipped EBs show a more substantial increase, ranging from 15 to 20\%. This can be attributed to the heightened energy drawn from battery-powered heating under colder ambient temperatures.

In contrast, during summer, HHS-equipped EBs decrease their energy usage by almost 10\%. EHS-equipped EBs show an even more significant decrease of 15 to 20\% compared to the median all-season consumption. However, this latter observation may be misleading as the EHS-equipped EBs lacked sufficient high-temperature data.

Generally, the all-season median consumption of each bus type is almost identical to the median autumn consumption.

Further investigation into temperature and weather dependence is needed to uncover additional factors impacting energy consumption in EBs.

\section{Temperature Analysis}

Fig.~\ref{fig:temp} demonstrates the temperature-dependent energy consumption of two Evobus EB models, with installed battery capacities of 396 and 441~kWh. Representing nearly two-thirds of the fleet and encompassing all three EB types, these models are used for a detailed examination of consumption behavior at, above, and below optimal operating temperatures.

\subsection{Consumption Behavior at Optimal Operating Temperature}

\begin{figure*}[t]
\centering
\includegraphics[width=\textwidth]{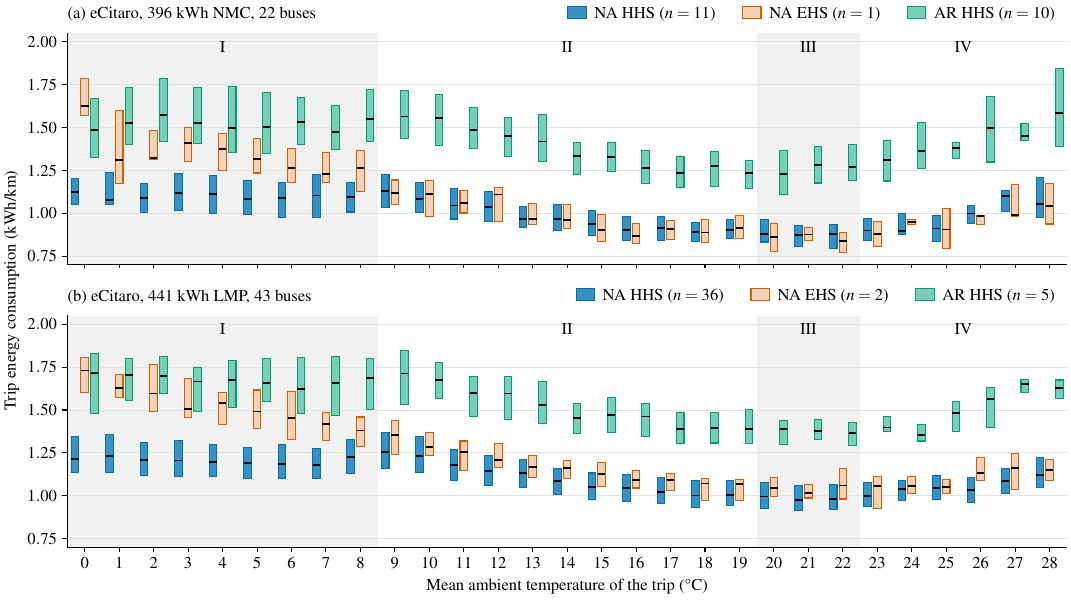}
\caption{Differentiated energy consumption of Evobus electric buses (EBs) by type. The labels AR and NA represent articulated and non-articulated EBs, respectively, while HHS and EHS denote hybrid heating system and electric heating system; $n$ is the number of buses. All EBs are equipped with heat pumps. Subplot (a) illustrates the consumption of 22 eCitaro EBs from Evobus, each equipped with a 396~kWh lithium nickel manganese cobalt (NMC) battery. Subplot (b) depicts the energy consumption of 43 EBs from the same manufacturer, but with 441~kWh lithium metal polymer (LMP) batteries. Shaded and unshaded bands mark the temperature ranges: I: below the threshold for fossil heating systems; II: between the threshold and optimal operating temperature; III: within the optimal operating temperature range; IV: above the optimal operating temperature. Outliers and whiskers are not included in the boxplot visualizations due to the significant spread in this large dataset. Only the range of the inner two quartiles and the median consumption in each evaluation point are shown to better illustrate the observable trends.}
\label{fig:temp}
\end{figure*}

The minimum average and median consumption across all bus models and their respective types is found between 20 and 22\degC, defined as the optimal operating temperature (see Fig.~\ref{fig:temp}, range III). Table~\ref{tab:fleet} details the specific consumption of each bus model and type under these conditions.

Starting with the 396~kWh Evobus models (Fig.~\ref{fig:temp}(a)), the non-articulated HHS EBs demonstrate a minimal consumption of 0.88~kWh/km. The articulated counterparts consume a minimum of 1.24~kWh/km, a 42\% increase.

Next, the 441~kWh EBs show similar trends. The non-articulated HHS buses consume a minimum average of 0.98~kWh/km, with the articulated version consuming 1.36~kWh/km, an increase of 39\%.

The non-articulated EHS EBs show the same behavior as the non-articulated HHS EBs for both bus models, with slight deviations of $\pm$\,4\%. The heating strategy seems unrelated to the minimal consumption at optimal operating temperature.

Instead, we observe a consistent $\sim$\,40\% consumption increase in articulated EBs compared to their non-articulated counterparts. This aligns with a 43\% increase in weight for articulated EBs and suggests a linear relationship between bus weight and energy consumption at optimal operating conditions, as previously suggested by \cite{ji2022}.

Finally, the comparison of the 441~kWh EBs (lithium metal polymer (LMP) batteries) and the 396~kWh models (lithium nickel manganese cobalt (NMC) batteries) reveals a 10 to 15\% higher energy consumption for the LMP models. Although the LMP buses have an 11\% higher battery capacity, their higher energy demand cancels this advantage. The increased demand is likely due to a potentially increased internal resistance of the LMP-type batteries and the heating energy necessary to maintain the operating temperature of 80\degC{} \cite{leichsenring}. Unfortunately, no detailed information is publicly available for the LMP battery type.

\subsection{Consumption Gradients above Optimal Operating \mbox{Temperatures}}

For rising temperatures above the optimal operation point, consumption increases linearly for all EBs, though the slopes vary (Fig.~\ref{fig:temp}, range IV). Relative consumption rises at an ambient temperature of 30\degC{} for each model and type are provided in Table~\ref{tab:fleet}. The table does not contain values for EHS buses, as few trips at such ambient temperatures were recorded. Their behavior mostly matches the non-articulated HHS EBs, as depicted in Fig.~\ref{fig:temp}.

In general, the energy consumption of non-articulated buses increases by about 20\% at 30\degC. In contrast, articulated buses show an almost double increase of about 35\%, implying that bus volume and surface area heavily impact the energy required for climate control. The increase in volume and surface area amounts to approximately 50\% with a length of 18~m over the non-articulated 12~m models.

\subsection{Consumption Gradients below Optimal Operating \mbox{Temperatures}}

This section examines the consumption patterns below optimal temperatures, differentiating between temperature ranges above and below the fossil heating system's activation threshold in HHS buses (Fig.~\ref{fig:temp}, ranges I and II).

The relative consumption increases of EBs at 9\degC{} and 0\degC{} are assessed based on the values provided in Table~\ref{tab:fleet}. Just above the threshold temperature, at 9\degC, an increase in consumption independent of fossil heating systems is most noticeable. The dataset includes a limited number of trips with an average ambient temperature below 0\degC. Consequently, this temperature has been selected for consumption comparisons at even lower temperatures.

\subsubsection{Behavior at Temperatures above the Fossil Heating Threshold}

As temperatures decrease, consumption increases similarly to the trend seen during rising temperatures. The non-articulated HHS EBs from both models in Fig.~\ref{fig:temp} show identical behavior with a maximum consumption increase of 28 to 29\% at an ambient temperature of 9\degC.

Surprisingly, the articulated buses in Fig.~\ref{fig:temp} are similar in behavior, with a relative increase of 27\% at 9\degC. From the previous analysis, the correlation between the volume and cooling energy consumption is also expected to apply to heating operations.

The non-articulated EHS buses in Fig.~\ref{fig:temp} demonstrate a slightly steeper increase in consumption for decreasing temperatures. At 9\degC, they show an increase of 32 to 36\%. The reason for this deviation between EHS and HHS strategies likely lies within the fossil heating system being momentarily activated for HHS buses as the temperature briefly falls below the threshold during a trip. The curves for both non-articulated types align at slightly higher temperatures, as observed in Fig.~\ref{fig:temp}.

The third model from Evobus, consisting of only non-articulated buses equipped with a battery of 243~kWh, behaves similarly to the models depicted in Fig.~\ref{fig:temp} in temperature range II.

Solaris' non-articulated HHS buses do not contain a heat pump, as they were shipped before 2021. Newer versions of this bus model are available with heat pumps. The missing heat pumps significantly influence the steepness of consumption increase for temperatures below the optimal operation point. At 9\degC, Solaris' buses consume 49 to 64\% more.

Solaris' only EHS EB (non-articulated) was shipped in 2022 and contains a heat pump. Compared to its non-articulated HHS counterparts of the same model without heat pumps, its consumption increases by 21~percentage points less at 9\degC. The efficiency in the heat generation of a heat pump is the presumed reason for those variances. Still, the relative increase of 43\% to its consumption at optimal operating temperature is significantly higher than for the non-articulated EBs from Evobus, potentially due to worse insulation.

\subsubsection{Behavior at Temperatures below the Fossil Heating Threshold}

When the fossil heating system activates at lower temperatures, consumption in HHS buses stabilizes at a 6 to 29\% increase relative to optimal operating conditions. The maximum energy demand is reached just above the threshold temperature for such EBs.

Generally, the values for all HHS EB models and types in Table~\ref{tab:fleet} indicate that manufacturers follow individual hybrid heating strategies depending on the bus model. Both manufacturers set the fossil heating system to almost take over the heating operation entirely for the bus models with the least installed capacity, i.e., Solaris 300~kWh EBs and Evobus 243~kWh EBs. HHS buses with more capacity receive less support from the fossil heating system.

The most significant deviations at lower temperatures are seen for EHS EBs. At 0\degC, they show a 70 to 94\% increase in energy consumption relative to optimal operating temperature. The seasonal analysis did not show such significant deviation as the average winter ambient temperature is approximately 6\degC, and only median values were compared.

In conclusion, buses with an HHS show a capped energy consumption at temperatures below the threshold temperature for fossil heating, which depends on the heating strategy defined by the manufacturer and the capacity of the bus model. The consumption behavior of EHS buses is not capped for lower temperatures and increases by at least 70\% at 0\degC{} compared to reference conditions. Hence, they have a significantly reduced range at such temperatures compared to an HHS counterpart. Finally, the buses from Solaris consume more and are more sensitive to ambient temperature than the buses from Evobus in this fleet, potentially due to worse thermal insulation and other reasons.

\section{Weather Analysis}

This section explores the impact of weather conditions on the fleet's energy consumption, specifically rainfall and snowfall.

\subsection{The Influence of Rainfall}\label{sec:rain}

\begin{figure}[t]
\centering
\includegraphics[width=\columnwidth]{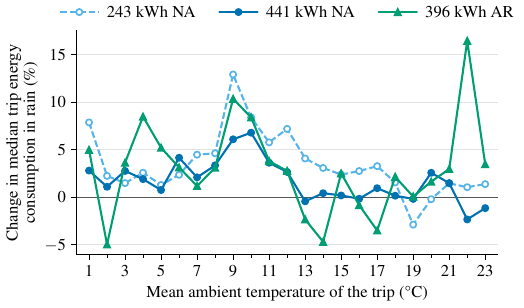}
\caption{Median consumption rate increase in rainy conditions, indicated by the binary value provided by \cite{dwd}, relative to dry conditions at temperatures between 1 and 23\degC. The results for three selected EB models differentiated by their battery capacity from Evobus are shown. AR and NA represent articulated and non-articulated EBs, respectively. All EBs in this comparison are using a hybrid heating system.}
\label{fig:rain}
\end{figure}

Rainfall is expected to affect the energy consumption of buses due to its considerable influence on driving dynamics, auxiliary device usage, and passenger behavior \cite{hofmann2005,corbet2023}. We performed an analysis similar to that in Fig.~\ref{fig:temp}, differentiating between trips with rainfall and those under dry conditions (no precipitation). This analysis measures the relative increase in median energy consumption during rainfall compared to dry conditions for a selection of three bus models, illustrated in Fig.~\ref{fig:rain}.

The results in Fig.~\ref{fig:rain} indicate that rainfall generally leads to increased energy consumption in EBs. In several cases, the evaluation shows a decrease of consumption for instances of rain or inexplicable peaks, e.g., the 396~kWh EBs at 22\degC{} in Fig.~\ref{fig:rain}. This is due to the limited quantity of trips with rainfall, especially at higher temperatures. We have restricted the temperature range from 1 to 23\degC{} to ensure a minimum of 10 trips for each depicted datapoint. However, given the sparse data on rainy trips, it is essential to underline that significant uncertainty is associated with conclusions based on singular peaks.

The most notable and consistent increase in energy demand, between 6 and 13\%, occurs at 9 to 10\degC{} across all bus models illustrated in Fig.~\ref{fig:rain}. This trend is consistent across other models in the fleet as well. The highest increase consistently occurs close to 10\degC{} and amounts to about 10\%.

Upon analyzing the weather data, we found that the heaviest rainfall usually occurs between 9 and 12\degC. A slight correlation is observed between energy consumption and the amount of precipitation, with heavier rainfall potentially amplifying the increase in energy consumption by up to 10\%. Yet, even under intense rain at the most sensitive ambient temperatures, the observable impact compared to dry conditions mostly remains under 10\%.

This increase in energy consumption can partly be attributed to increased frictional resistance as tires displace water \cite{corbet2023}. Auxiliary loads such as dehumidifying the cabin air, lights, fans, and wipers add further demand.

\subsection{The Influence of Snow}

In addition to rainfall, snow and ice can further degrade road conditions, leading to increased energy dissipation. Tires pushing aside snow and a higher probability of wheel slippage contribute to this increase.

Although more extensive data is needed to validate snowfall's significance, preliminary observations indicate a moderate impact on energy consumption, with a typical increase of less than 5\% in battery demand.

According to some literature \cite{hofmann2005,ryus2003}, adverse weather negatively affects passenger comfort, prompting passengers to seek alternative modes of transport or even cancel trips. This leads to reduced ridership, decreasing total bus weight and, consequently, energy consumption \cite{ji2022}. Hence, it can be inferred that ridership becomes more influential under cold and snowy conditions.

\section{Conclusion}

This in-depth analysis of the energy consumption patterns of an EB fleet operated by Hamburger Hochbahn AG reveals a multifaceted interplay between temperature, bus type, heating strategy, and weather conditions that affect energy efficiency. The ideal mean ambient temperature range for minimizing energy consumption was identified as 20 to 22\degC, with deviations from this range triggering a linear increase in energy demand primarily due to bus climate control needs. For non-articulated buses, energy demand increased by 1.5 to 2.5\% per 1~K deviation above 22\degC, and 3.5\% per 1~K for articulated buses. For temperatures below 20\degC, the increase for all Evobus EBs was between 2.5 and 3.5\% per 1~K deviation, albeit this applies only above the fossil heating threshold.

Significant correlations were discovered between the vehicle's mass and energy consumption, with articulated buses consuming more energy than non-articulated ones. Additionally, a strong link between vehicle length and energy consumption at temperatures above 22\degC{} was noted. Although additional space and seats for passengers have a bearing on energy consumption, fully loaded articulated buses offer a higher energy efficiency per passenger. The passenger capacity is increased by 66\% with a $\sim$\,40\% increase in consumption at temperatures below 22\degC, underscoring the importance of expected ridership in bus fleet planning. The increased energy demand for cooling largely offsets this advantage at ambient temperatures of 30\degC.

A distinctive feature of the examined bus fleet is the HHS combining electric and fossil fuel sources. The transition from electric to fossil fuel heating at low temperatures mitigates excessive energy consumption. While external factors do not heavily influence the operating range of such EBs, the reliance on fossil fuels contradicts the transition towards a fully electrified and sustainable operation. However, EBs operating with electric-only heating exhibit a massive increase in energy consumption at low temperatures, reinforcing the value of HHSs.

Furthermore, the influence of meteorological conditions on energy consumption was assessed. Rainfall generally results in a minor increase in energy use, occasionally reaching up to 10\%. At the same time, the impact of snowfall is less definitive, usually leading to less than a 5\% increase in energy demand.

Ultimately, the findings highlight the complex, interrelated factors affecting energy consumption in EBs. They underscore the necessity of ongoing research to refine energy optimization strategies and enhance the efficiency and ecological sustainability of the electric bus transportation sector.

For future research, the impact of passenger load and city topography should be investigated as it could have a substantial influence on the consumption behavior.

\section*{Data Availability}
The raw data of the bus fleet is published as open data in agreement with Hamburger Hochbahn AG \cite{dataset}. The data generated by the simulations with SimSES and the SimSES version used are also available at \cite{dataset}. The reference leads to the media and publications repository of the Technical University of Munich.

\section*{CRediT Authorship Contribution Statement}
Sammy Jablonski: Conceptualization, Methodology, Software, Formal analysis, Investigation, Writing -- Original Draft, Visualization. Benedikt Tepe: Methodology, Writing -- Review \& Editing. Yuqing Zhao: Investigation, Writing -- Original Draft, Visualization. Andreas Jossen: Resources, Writing -- Review \& Editing, Supervision.

\section*{Acknowledgment}
The authors gratefully acknowledge the cooperation and data supply provided by Hamburger Hochbahn AG, without which this work would not have been possible. This research was financially supported by the German Federal Ministry of Education and Research (BMBF) under the \emph{SimBAS} project (Grant No. 03XP0338A), managed by Project Management Jülich. The authors assume full responsibility for the content of this publication.

\IEEEtriggeratref{17}
\bibliographystyle{IEEEtran}
\bibliography{references}

\end{document}